\documentclass[aps,prl,reprint,amsmath,amssymb,superscriptaddress,floatfix]{revtex4-2}
\usepackage{graphicx}
\usepackage{bm}
\usepackage[colorlinks=true,citecolor=blue,linkcolor=blue,urlcolor=blue]{hyperref}
\newcommand{\Q}{\bm Q}
\newcommand{\kk}{\bm k}
\newcommand{\qq}{\bm q}
\newcommand{\rr}{\bm r}

\begin{document}
\title{Activating Hidden Odd-Parity Magnons with Coherent Phonons}
\author{Xiaonong Shen}
\affiliation{Physics Department, Materials Genome Institute, State Key Laboratory of Advanced Refractories, Institute for Quantum Science and Technology, Shanghai University, Shanghai 200444, China}
\author{Dingkun Shi}
\affiliation{Institute of Theoretical Physics, Shanxi University, Taiyuan 030006, China}
\affiliation{Physics Department, Materials Genome Institute, State Key Laboratory of Advanced Refractories, Institute for Quantum Science and Technology, Shanghai University, Shanghai 200444, China}
\author{Cheng Tang}
\email{chengtang@shu.edu.cn}
\affiliation{Physics Department, Materials Genome Institute, State Key Laboratory of Advanced Refractories, Institute for Quantum Science and Technology, Shanghai University, Shanghai 200444, China}
\author{Wei Ren}
\email{renwei@shu.edu.cn}
\affiliation{Physics Department, Materials Genome Institute, State Key Laboratory of Advanced Refractories, Institute for Quantum Science and Technology, Shanghai University, Shanghai 200444, China}
\date{\today}
\begin{abstract}
We reveal how coherent polar phonons activate hidden odd-parity magnons in collinear spin-degenerate antiferromagnets. In our spin--phonon model, periodic ligand motion bends superexchange paths, breaking combined inversion and time-reversal symmetry and inducing a dynamical Dzyaloshinskii--Moriya interaction. This interaction produces $p$-wave magnon spin splitting that reverses with the phonon displacement. As a result, the oscillating spin texture drives a transverse ac spin current without a temperature gradient, providing a dynamical readout of the activated magnons. Rotating the pump polarization reorients the texture and thereby steers the current. Finally, first-principles calculations identify two infrared phonons in bulk $\mathrm{K_2NiF_4}$ that induce the predicted odd-parity splitting. These findings establish a route to activate, control, and probe odd-parity magnons through coherent lattice motion.
\end{abstract}
\maketitle

\emph{Introduction.}
Antiferromagnets with zero net magnetization can host distinct dispersions for magnons of opposite spin. Magnetic symmetry constrains the momentum dependence of their energy splitting, giving rise to different spin textures in reciprocal space. Altermagnets realize an even-parity magnon splitting that remains unchanged under momentum reversal~\cite{Smejkal2023}. Odd-parity magnons instead exhibit a splitting that changes sign between $\kk$ and $-\kk$. Recent proposals for generating these excitations with circularly polarized light show that their spin texture can be created through external driving~\cite{Zhang2026}. This possibility motivates exploring how other controllable degrees of freedom can activate and manipulate odd-parity magnons in spin-degenerate antiferromagnets.

The microscopic origin of odd-parity magnon splitting lies in the magnetic interactions and their arrangement across the lattice. Dzyaloshinskii--Moriya interactions (DMI) in polar antiferromagnets can produce such splitting~\cite{Du2026}, while transport measurements in cycloidal $\mathrm{BiFeO_3}$ provide evidence for its ferroelectric switching~\cite{Liang2026}. These studies connect the magnon spin texture to the polar structure and exchange geometry. In collinear antiferromagnets with inversion-related magnetic sublattices, however, combined inversion and time reversal ($PT$) protect spin degeneracy. Inversion symmetry at an exchange-bridge midpoint also forbids DMI on that bond~\cite{Moriya1960}. Distorting these bridges could therefore supply an interaction absent at equilibrium, provided that the induced contributions combine into an odd-in-momentum magnon splitting.

\begin{figure}[t]
\includegraphics[width=0.9\columnwidth]{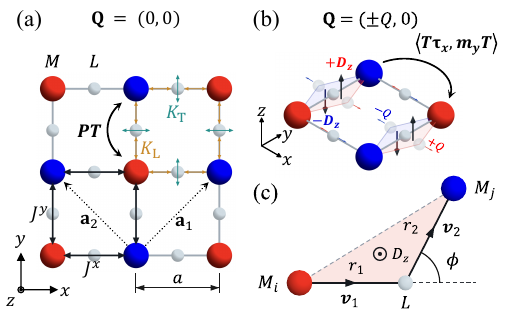}
\caption{Spin--phonon model. (a) Magnetic ions $M$ with opposite spins (red and blue) and ligands $L$ (gray). Arrows denote exchange (black), longitudinal and transverse stiffnesses (gold and teal), and magnetic primitive vectors (dotted), $|\bm a_1|=|\bm a_2|=\sqrt{2}a$. (b) Opposite distortions of the $x$-polarized phonon ($+Q$ in red and $-Q$ in blue), induced DMI (black arrows), and residual symmetries. (c) Bent $+y$ bridge for $Q_x>0$ with DMI along $+z$ ($\odot$).}
\label{fig:model}
\end{figure}

Coherent polar phonons offer a way to generate and control these bond distortions. The pump frequency and polarization select ionic displacement patterns, allowing particular exchange paths to be modulated on ultrafast time scales. Theoretical and experimental studies of magnetophononics have established that resonant lattice excitation can substantially modify magnetic interactions~\cite{Fechner2018,Afanasiev2021}. Transverse ligand motion can additionally induce dynamical DMI by breaking the local inversion symmetry of an exchange bridge~\cite{Cepas2004,Ma2025}. The phonon eigenvector determines how these interactions develop on different bonds, while the coherent oscillation reverses their signs periodically. This connects the activation problem to the dynamical question of how the driven exchange geometry shapes the magnon spin texture and what spin response can reveal its evolution.

In this Letter, we show for the first time that coherent polar phonons activate hidden odd-parity magnons in $PT$-symmetric collinear antiferromagnets. Our square-lattice spin--phonon model establishes how periodic bending of superexchange paths induces DMI and produces $p$-wave magnon splitting that reverses with the phonon displacement. The phonon amplitude controls the splitting magnitude, while the pump polarization selects the texture orientation. We further show that this dynamical spin texture drives a transverse ac spin current without a temperature gradient. Rotating the pump polarization thereby steers the current through the texture, providing optical control and a dynamical readout. Finally, first-principles calculations identify two infrared phonons in bulk $\mathrm{K_2NiF_4}$ that induce the predicted splitting and reproduce the model's amplitude dependence, establishing a material basis for phonon activation of odd-parity magnons.

\emph{Symmetry and spin--phonon model.}
Magnetic ions $M$ form a square lattice of spacing $a$ with a nonmagnetic ligand $L$ at each bond midpoint [Fig.~\ref{fig:model}(a)]. Each unit cell contains one magnetic ion and two ligands. Neighboring moments in the N\'eel state are antiparallel along $z$. The $\sqrt{2}a\times\sqrt{2}a$ magnetic primitive cell contains two magnetic ions and four ligands. At equilibrium, bond-centered inversion exchanges the sublattices. With total $S^z$ conserved, $PT$ enforces magnon spin degeneracy throughout the Brillouin zone.

We describe longitudinal and transverse ligand motion with the force constants $K_L$ and $K_T$. The six in-plane modes at $\Gamma$ comprise two translations and two optical doublets. We focus on the lower doublet, whose two components are degenerate by fourfold symmetry. Its $x$-polarized component bends the bonds along $y$, while the $y$-polarized partner follows by a $90^\circ$ rotation [Fig.~\ref{fig:model}(b)].

With the center of mass fixed, the mass-weighted doublet coordinates $\Q=(Q_x,Q_y)$ satisfy $\sum_\kappa m_\kappa|\bm u_\kappa|^2=|\Q|^2$ per unit cell. Through the mode effective charge, the pump polarization selects a linear combination of the two components [Supplemental Material (SM)~\cite{SupplementalMaterial}, Sec.~I\,A].\nocite{ShenMagBerry2026,MAGNDATA1249,Kresse1996,Blochl1994,KresseJoubert1999,Perdew1996,Dudarev1998,Greven1995,Togo2023,Xiang2011,Sabani2020}

The bond distortions modulate the nearest-neighbor Hamiltonian for dimensionless spins of length $S$,
\begin{equation}
 \begin{aligned}
 &H_s[\Q]=\sum_{\rr}\bigl[
    J^x\bm S_{\rr}\cdot\bm S_{\rr+a\hat{\bm x}}
   +J^y\bm S_{\rr}\cdot\bm S_{\rr+a\hat{\bm y}}\\
 &\qquad{}+D_z^x(\bm S_{\rr}\times\bm S_{\rr+a\hat{\bm x}})_z
          +D_z^y(\bm S_{\rr}\times\bm S_{\rr+a\hat{\bm y}})_z\\
 &\qquad{}-K_0(S^z_{\rr})^2\bigr].
 \end{aligned}
 \label{eq:spinH}
\end{equation}
Superscripts label the directed $+x$ and $+y$ bonds, each counted once. The antiferromagnetic exchange and axial DMI depend on $\Q$ through the bridge geometry, while the easy-axis anisotropy $K_0>0$ is kept fixed.

In Fig.~\ref{fig:model}(c), $\bm v_1$ points from $M_i$ to $L$ and $\bm v_2$ from $L$ to $M_j$. Their lengths are $r_1$ and $r_2$, respectively. The angle $\phi$ between them vanishes for a straight bridge. With equilibrium $M$--$L$ distance $r_0=a/2$ and radial exponent $\nu$, we take
\begin{equation}
 J=J_0\left(\frac{r_0^2}{r_1r_2}\right)^\nu\cos^2\phi.
 \label{eq:geometry}
\end{equation}
Bending reduces the angular factor in Eq.~\eqref{eq:geometry} and induces a DMI normal to the bridge plane~\cite{Moriya1960,Keffer1962}. Assuming the same radial dependence, we write
\begin{equation}
 D_z=D_*\left(\frac{r_0^2}{r_1r_2}\right)^\nu
       \frac{(\bm v_1\times\bm v_2)_z}{r_1r_2}.
 \label{eq:geometryD}
\end{equation}
Here $D_*$ sets the DMI energy scale. Displacing $L$ along $+x$ on the $+y$ bridge gives $(\bm v_1\times\bm v_2)_z>0$. Reversing $\Q$ interchanges $r_1$ and $r_2$ and reverses the cross product. The exchange is therefore even in $\Q$, whereas the DMI is odd. To leading order, $J-J_0$ is quadratic in $\Q$, while $D_z^x=-gQ_y$ and $D_z^y=gQ_x$, with $g=(\partial D_z^y/\partial Q_x)_0$ (SM, Sec.~I\,B).

The relation between opposite displacements also follows from symmetry. At fixed $\kk$, $PT$ relates opposite-spin magnons in the $+\Q$ and $-\Q$ structures. Within either structure, time reversal combined with a one-site translation $\tau_x$ or $\tau_y$ pairs opposite spins at opposite momenta.

For $\Q=(Q,0)$, $T\tau_x$ and $m_yT$ remain symmetries [Fig.~\ref{fig:model}(b)]. The combined operation $m_yT$, with $m_y:y\mapsto-y$, preserves $S^z$ and reverses $k_x$. Its product with $T\tau_x$ pairs opposite spins at $(k_x,\pm k_y)$, enforcing degeneracy along $k_y=0$. A $90^\circ$ rotation gives the node $k_x=0$ for $\Q=(0,Q)$ (SM, Sec.~I\,D).

\begin{figure}[t]
\includegraphics[width=\columnwidth]{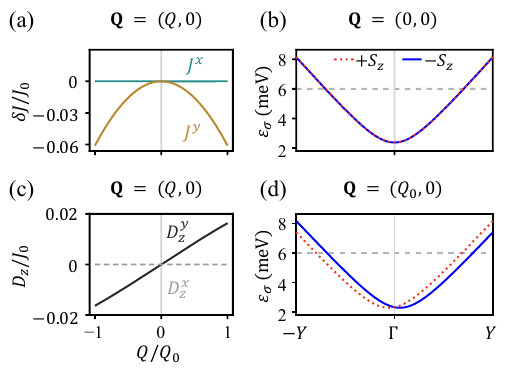}
\caption{Exchange interactions and magnon spin splitting for $\Q=(Q,0)$. (a),(c) Change in exchange $\delta J=J-J_0$ and axial DMI in units of $J_0$. (b),(d) Magnon bands at $Q=0$ and $Q=Q_0=0.60~\text{\AA}\sqrt{\mathrm u}$ along $-Y$--$\Gamma$--$Y$, with $Y=(0,0.1\pi/a)$. Red dotted and blue solid curves denote spins $+\hbar$ and $-\hbar$. Horizontal lines mark the $6$-meV cut in Fig.~\ref{fig:texture}.}
\label{fig:spectrum}
\end{figure}

\begin{figure}[!ht]
\centering
\includegraphics[width=0.9\columnwidth]{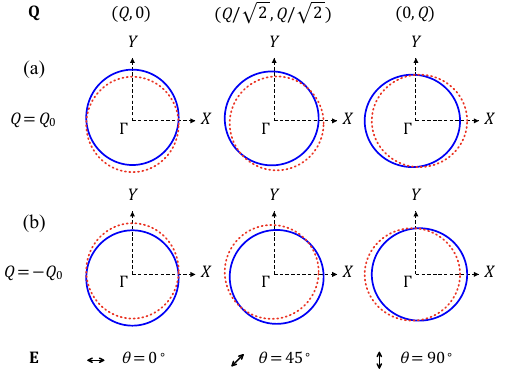}
\caption{Magnon contours at $6$~meV. Double-headed arrows show the pump polarization at angle $\theta$ to $x$. Rows (a) and (b) correspond to $Q=Q_0$ and $-Q_0$, respectively. Red dotted and blue solid curves denote spins $+\hbar$ and $-\hbar$. Dashed arrows point toward $X=(0.1\pi/a,0)$ and $Y$ on the same scale.}
\label{fig:texture}
\end{figure}

\begin{figure*}[t]
\centering
\includegraphics[width=0.9\textwidth]{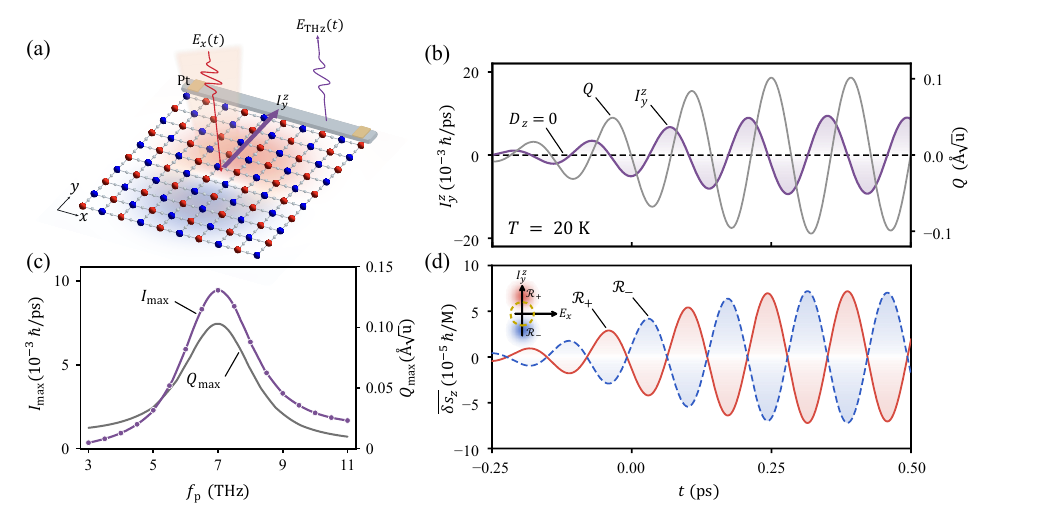}
\caption{Phonon-driven spin transport at $20$~K. (a) Spin current (arrow) and spin accumulation (shading) for an $x$-polarized pulse. Pt and the emitted field illustrate a proposed measurement. (b) Phonon coordinate and spin current at the spot center. The dashed curve gives the current without DMI. (c) Peak magnitudes in (b) versus pump frequency $f_p$. (d) Excess spin per site in disks $\mathcal R_\pm$ of radius $0.88a$ centered at $(0,\pm2.2a)$. Spin and current are sublattice averages.}
\label{fig:dynamics}
\end{figure*}

\emph{Phonon-induced magnon splitting.}
For $x$ polarization, the $M$--$L$--$M$ bonds along $x$ remain straight, with $J^x\simeq J_0$ and $D_z^x=0$. Along $y$, bending reduces $J^y$ by about $6\%$ at $Q=\pm Q_0$, while $D_z^y$ changes sign between the two distortions [Figs.~\ref{fig:spectrum}(a),(c)]. We use $S=1$, $J_0=8.85$~meV, and $K_0\simeq0.04$~meV in Figs.~\ref{fig:spectrum}--\ref{fig:dynamics} (SM, Table~S1).

At fixed $\Q$, linear spin-wave theory~\cite{HolsteinPrimakoff1940,Colpa1978} gives the magnon energy for spin $\sigma\hbar$ ($\sigma=\pm1$),
\begin{equation}
 \varepsilon_\sigma(\kk,\Q)
 =S\sqrt{A^2-(B_{\kk}-\sigma C_{\kk})^2}.
 \label{eq:spectrum}
\end{equation}
Here $A=2(J^x+J^y)+2K_0$. The spin projection along $z$ distinguishes the branches even at crossings. The exchange and DMI enter through the even and odd functions of momentum, respectively,
\begin{equation}
 \begin{aligned}
  B_{\kk} &= 2J^x\cos(k_xa)+2J^y\cos(k_ya),\\
  C_{\kk} &= 2D_z^x\sin(k_xa)+2D_z^y\sin(k_ya).
 \end{aligned}
 \label{eq:BC}
\end{equation}
For an $x$-polarized phonon, the ligands on the $+y$ and $-y$ bonds move in phase, but the two exchange paths bend in opposite senses. The opposite DMI vectors generate the sine terms in $C_{\kk}$ and split the spin branches. Equation~\eqref{eq:spectrum} gives $\Delta\varepsilon=\varepsilon_+-\varepsilon_-=4S^2B_{\kk}C_{\kk}/(\varepsilon_++\varepsilon_-)$ (SM, Sec.~I\,D). This signed splitting vanishes at $Q=0$ and reverses with either $\kk$ or $\Q$. At $Q_0$ it reaches $+0.77$~meV at $Y$ and $-0.77$~meV at $-Y$ [Figs.~\ref{fig:spectrum}(b),(d)].

To make the polarization dependence explicit, we expand the splitting near $\Gamma$ for small $\Q$. Using $B_{\kk}\simeq4J_0$ and $C_{\kk}\simeq2ga(Q_xk_y-Q_yk_x)$, we obtain to leading order
\begin{equation}
 \Delta\varepsilon(\kk,\Q)
 \simeq\frac{16S^2J_0ga}{\varepsilon_\Gamma^{(0)}}
       (Q_xk_y-Q_yk_x).
 \label{eq:pwave}
\end{equation}
Here $\varepsilon_\Gamma^{(0)}=2S\sqrt{K_0(4J_0+K_0)}$ is the equilibrium gap. At fixed small $|\kk|$, the $p$-wave splitting vanishes along the phonon polarization and reaches its maximum magnitude perpendicular to it. Figures~\ref{fig:spectrum} and \ref{fig:texture} use the full dispersion in Eq.~\eqref{eq:spectrum}.

\emph{Polarization-dependent magnon spin textures.}
Figure~\ref{fig:texture} shows the $6$-meV contours. For $\Q=(Q,0)$, DMI shifts the two branches in opposite directions along $k_y$~\cite{Cheng2016,Gitgeatpong2017}. The contour centers lie at $(0,-\sigma\varphi_y/a)$, where $\varphi_y=\arctan(D_z^y/J^y)$ is the phase of $J^y+iD_z^y$ (SM, Sec.~I\,C). The contour separation grows with the phonon amplitude. Reversing the displacement interchanges the contours [Figs.~\ref{fig:texture}(a),(b)].

A pump polarized at angle $\theta$ to $x$ selects $\Q=Q(\cos\theta,\sin\theta)$. At $\theta=0^\circ$, $45^\circ$, and $90^\circ$, the contours separate along $k_y$, $[\bar110]$, and $k_x$, respectively [Fig.~\ref{fig:texture}(a)]. For example, at $45^\circ$, $D_z^y=-D_z^x=gQ/\sqrt2$ to first order. The sine terms cancel along $[110]$ and add along $[\bar110]$, preserving the maximum splitting to leading order near $\Gamma$. For these three polarizations, symmetry fixes the node along the field. At general angles the tangent to the nodal line at $\Gamma$ follows the polarization to first order in $Q$ (SM, Sec.~I\,D).

The spectra in Figs.~\ref{fig:spectrum} and \ref{fig:texture} describe fixed phonon displacements. Under a spatially uniform harmonic drive of period $\mathcal T$, $\Q(t+\mathcal T/2)=-\Q(t)$, so the DMI and instantaneous spin splitting reverse every half cycle. The two spin sectors therefore undergo the same evolution shifted by half a period and have identical Floquet quasienergies for stable modes (SM, Sec.~I\,F). This differs from the odd-parity splitting induced by circularly polarized light in an effective Floquet Hamiltonian~\cite{Zhang2026}.

To resolve the spin dependence within each period, we use the retarded propagator $G^R_\sigma$ of an undistorted magnon mode between $t-\tau/2$ and $t+\tau/2$. Momentum reversal and a half-period shift relate the propagators of opposite spins, giving the following relation for the $n$th harmonic in $t$,
\begin{equation}
 G^R_{+,n}(\kk,\tau)=(-1)^nG^R_{-,n}(\kk,\tau)
                   =G^R_{-,n}(-\kk,\tau).
 \label{eq:harmonic}
\end{equation}
The spin difference therefore resides in odd temporal harmonics [Eq.~\eqref{eq:harmonic}]. Near $\Gamma$, the first harmonic retains the $p$-wave pattern of Eq.~\eqref{eq:pwave} to linear order in $\Q$. A finite uniform pulse breaks the half-period symmetry but preserves the sign reversal between $Y$ and $-Y$ (SM, Fig.~S1).

\emph{Dynamical spin readout.}
For a uniform $x$-polarized phonon, the phase $\varphi_y\simeq gQ_x/J_0$ controls the contour separation in Fig.~\ref{fig:texture} and is conjugate to the spin current along $y$. Varying it at fixed $|J^y+iD_z^y|$ and longitudinal exchange gives (SM, Sec.~II\,A)
\begin{equation}
 \frac{\partial H_s}{\partial\varphi_y}
 =\sum_{\langle ij\rangle_{+y}}\hat I^z_{i\to j}.
 \label{eq:phase-current}
\end{equation}
For a static displacement the thermally weighted group velocities cancel within each branch in equilibrium. Under periodic driving, $\varphi_y(t)$ acts as a spin vector potential~\cite{Sentef2007} and drives a transverse ac spin current [Eq.~\eqref{eq:phase-current}].

For the $x$-polarized pump in Fig.~\ref{fig:dynamics}(a) the phonon coordinate obeys
\begin{equation}
 \ddot{\Q}+2\gamma_{\rm ph}\dot{\Q}
       +\Omega_0^2\Q=Z_{\rm mode}\bm E(t).
 \label{eq:phononmotion}
\end{equation}
Here $Z_{\rm mode}$ is the mode effective charge and $\gamma_{\rm ph}$ the amplitude decay rate. The resonant $7$-THz Gaussian pulse drives a peak displacement of $0.103~\text{\AA}\sqrt{\mathrm u}$ ($0.17Q_0$) for $\gamma_{\rm ph}^{-1}=2$~ps (SM, Sec.~III\,B).

We represent the finite pump spot by a Gaussian displacement profile $f(\rr)=\exp[-|\rr|^2/(2w^2)]$, with $w=2.2a$. Its Fourier components $Q_{\qq}(t)=f_{\qq}Q(t)$ modulate the exchange and DMI (SM, Secs.~II\,B and III\,B). Starting from thermal equilibrium at a uniform temperature of $20$~K, the spins evolve without a heat bath.

\begin{samepage}
With $\hat V_{-\qq}=(\partial H_s/\partial Q_{\qq})_0$, linear response theory gives the spin current~\cite{Kubo1957}
\begin{equation}
 \begin{split}
 \delta I_y^z(\qq,t)={}&
 \left\langle\frac{\partial\hat I_y^z(\qq)}{\partial Q_{\qq}}\right\rangle_0
 Q_{\qq}(t)\\
 &{}+\int_{t_0}^{t}dt'\,
 \chi^R_{I_y,V}(\qq,t-t')Q_{\qq}(t').
 \end{split}
 \label{eq:response}
\end{equation}
\end{samepage}
The first term is the instantaneous change of the current operator, and the second describes the response of spin correlations to earlier displacements. Their sum accounts for the phase shift between $Q$ and $I_y^z$ [Fig.~\ref{fig:dynamics}(b), SM, Sec.~II\,C].

Evaluating this response at $20$~K gives a peak ac spin current of $9.4\times10^{-3}\hbar/\mathrm{ps}$ per bond at the spot center [Fig.~\ref{fig:dynamics}(b)]. Removing DMI from both the Hamiltonian and the current operator eliminates this response because the exchange contribution cancels upon sublattice averaging (SM, Sec.~II\,D). At fixed pump amplitude and duration, both the current and displacement peak near the phonon resonance [Fig.~\ref{fig:dynamics}(c)].

\begin{samepage}
This current produces local spin accumulation wherever its divergence is nonzero. In the disks $\mathcal R_\pm$ on opposite sides of the spot [Fig.~\ref{fig:dynamics}(d)], the accumulated spin follows from the net boundary flux,
\begin{equation}
 \frac{d}{dt}\overline{\delta s_z}^{\,\pm}(t)
 =-\frac{1}{N_\pm}
   \sum_{\substack{i\in\mathcal R_\pm\\j\notin\mathcal R_\pm}}
   \delta I^z_{i\to j}(t),
 \label{eq:continuity}
\end{equation}
where $\overline{\delta s_z}^{\,\pm}$ is the excess spin per site and $N_\pm=4$. We average over sublattices before evaluating the spin and flux (SM, Sec.~II\,D).
\end{samepage}

For $x$ polarization, the two disks acquire opposite excess spins that reverse roughly every half cycle and reach $7.2\times10^{-5}\hbar$ per site [Fig.~\ref{fig:dynamics}(d)]. Switching to $y$ polarization rotates the $p$-wave texture by $90^\circ$ [Fig.~\ref{fig:texture}(a)], redirecting the current along $x$ and separating opposite spins along that direction (SM, Fig.~S2).

A lateral Pt strip could convert the transmitted spin current into a charge current parallel to the pump field through the inverse spin Hall effect~\cite{Vaidya2020,Qiu2025}. The phonon resonance [Fig.~\ref{fig:dynamics}(c)] and oscillations after the pulse (SM, Sec.~III\,B) could help identify the phonon contribution among other optically induced spin currents~\cite{Proskurin2018,Bostrom2021,Fujiwara2023,Hegstad2025,Ursin2026} (SM, Sec.~IV).

\begin{figure}[!ht]
\includegraphics[width=\columnwidth]{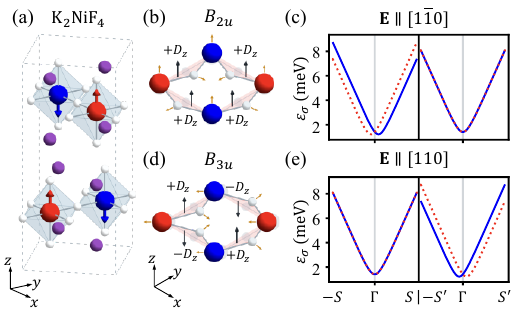}
\caption{Phonon-selected magnon splitting in bulk $\mathrm{K_2NiF_4}$. (a) Magnetic cell with Ni spins along $+z$ (red) and $-z$ (blue), where $z\parallel[001]$. F and K are white and purple. (b),(d) Ligand displacements (gold) and DMI (black) for $B_{2u}$ and $B_{3u}$. (c),(e) Corresponding spin-resolved bands at $Q=0.60~\text{\AA}\sqrt{\mathrm u}$ in the uniaxial model. Red dotted and blue solid lines denote magnon spin projections $+\hbar$ and $-\hbar$ along $z$, respectively. The path endpoints $S$ and $S'$ lie along $[110]$ and $[1\bar10]$ at $|\kk|a=0.35$.}
\label{fig:material}
\end{figure}

\emph{Material realization.}
Bulk $\mathrm{K_2NiF_4}$ has square $\mathrm{NiF_2}$ layers separated by nonmagnetic KF layers~\cite{Lines1967} [Fig.~\ref{fig:material}(a)]. Straight Ni--F--Ni bonds connect $S=1$ Ni moments antiparallel along $[001]$~\cite{Legrand1962,Birgeneau1969}. The absence of resolved $c$-axis magnon dispersion~\cite{Skalyo1969} makes it a quasi-two-dimensional realization of our model [Fig.~\ref{fig:model}(a)].

Far-infrared measurements have characterized its polar phonons~\cite{Strobel1982}. Among the four in-plane pairs, our calculations identify the pair near $7$~THz as having the largest transverse F displacement per unit $Q$ (SM, Fig.~S4). In the magnetic structure of Fig.~\ref{fig:material}(a), this parent $E_u$ doublet splits into $B_{2u}$ ($7.056$~THz) and $B_{3u}$ ($7.096$~THz), polarized along $[1\bar10]$ and $[110]$, respectively. Each diagonal pump polarization selects its mode in linear response even when the bandwidth spans both frequencies.

\begingroup\clubpenalty=10000
Four-state mapping of first-principles energies gives $J$ and $D_z$ for each frozen mode (SM, Sec.~V\,C and Table~S2). For both modes, the exchange decreases approximately as $Q^2$, while $D_z$ varies nearly linearly with $Q$ and reverses sign with the displacement (SM, Fig.~S5(a),(b)). These first-principles trends closely follow the predictions of our spin--phonon model [Figs.~\ref{fig:spectrum}(a),(c)]. For example, at $Q=0.60~\text{\AA}\sqrt{\mathrm u}$ per seven-atom primitive cell, both modes reduce the Ni--F--Ni angle from $180^\circ$ to $174.2^\circ$ and $J$ from $8.71$ to about $8.15$~meV.
\par\endgroup

As shown in Figs.~\ref{fig:material}(b),(d), the two modes bend the $+y$ bond in the same direction but the $+x$ bond in opposite directions. The resulting DMI has the same sign on both bonds for $B_{2u}$ ($D_z^x=D_z^y=0.178$~meV), so the sine terms in Eq.~\eqref{eq:BC} add along $[110]$ and cancel along $[1\bar10]$. For $B_{3u}$, the opposite signs ($-D_z^x=D_z^y=0.176$~meV) interchange these directions.

We evaluate Eq.~\eqref{eq:spectrum} with these couplings and $K_0=0.0153$~meV, neglecting interlayer exchange. At $|\kk|a=0.272$, the signed splitting reaches $+1.37$~meV toward $S$ for $B_{2u}$ and $-1.36$~meV toward $S'$ for $B_{3u}$ [Figs.~\ref{fig:material}(c),(e)]. Both signs reverse with momentum. At fixed $|Q|$, switching between the two diagonal pump polarizations thus rotates the $p$-wave spin texture by $90^\circ$ with little change in the peak splitting. At the smaller amplitude $Q=0.16~\text{\AA}\sqrt{\mathrm u}$, the splitting magnitude remains about $0.4$~meV at the same respective momenta (SM, Fig.~S5(c)). Biaxial anisotropy opens a small gap at the crossing but leaves the peak splittings nearly unchanged (SM, Fig.~S6).

\begingroup\clubpenalty=10000
\emph{Conclusion.}
Coherent polar phonons activate hidden odd-parity magnons in spin-degenerate antiferromagnets through DMI induced by periodic bending of superexchange paths. The resulting $p$-wave spin texture reverses with the phonon displacement and drives a transverse ac spin current at uniform temperature. Rotating the pump polarization reorients the texture and thereby steers the current, linking optical control to a dynamical spin readout.
\par\endgroup

First-principles calculations identify two infrared phonons in $\mathrm{K_2NiF_4}$ that induce the predicted splitting. Its weakly coupled square $\mathrm{NiF_2}$ layers make it a close realization of our two-dimensional model~\cite{Lines1967}. Similar Ni--F--Ni bridges in cubic $\mathrm{KNiF_3}$, where polar phonons also bend the exchange paths~\cite{Jayakrishnan2026}, suggest an extension to three-dimensional magnets. Other exchange networks could support $f$- or $h$-wave magnons~\cite{Zhang2026,LiuHierarchy2026} when symmetry excludes lower-order terms, with their splitting set by the DMI generated on the relevant bonds (SM, Sec.~I\,E). These findings extend the search for dynamically controllable odd-parity magnons to magnets with spin-degenerate equilibrium spectra.

\begin{acknowledgments}
This work was supported by the National Natural Science Foundation of China (Grant Nos.~W2643047, 12674112, and 52130204) and the Shanghai Technical Service Computing Center of Science and Engineering, Shanghai University. C.T. acknowledges support from the Science and Technology Commission of Shanghai Municipality (Grant Nos. 25ZR1402162 and 25511103400).
\end{acknowledgments}

\emph{Data availability.---}The model and material parameters are given in Tables~S1 and S2 of the Supplemental Material~\cite{SupplementalMaterial}. Additional data and code are available from the corresponding authors upon reasonable request.

\input{reference.bbl}

\begin{thebibliography}{42}%
\makeatletter
\providecommand \@ifxundefined [1]{%
 \@ifx{#1\undefined}
}%
\providecommand \@ifnum [1]{%
 \ifnum #1\expandafter \@firstoftwo
 \else \expandafter \@secondoftwo
 \fi
}%
\providecommand \@ifx [1]{%
 \ifx #1\expandafter \@firstoftwo
 \else \expandafter \@secondoftwo
 \fi
}%
\providecommand \natexlab [1]{#1}%
\providecommand \enquote  [1]{``#1''}%
\providecommand \bibnamefont  [1]{#1}%
\providecommand \bibfnamefont [1]{#1}%
\providecommand \citenamefont [1]{#1}%
\providecommand \href@noop [0]{\@secondoftwo}%
\providecommand \href [0]{\begingroup \@sanitize@url \@href}%
\providecommand \@href[1]{\@@startlink{#1}\@@href}%
\providecommand \@@href[1]{\endgroup#1\@@endlink}%
\providecommand \@sanitize@url [0]{\catcode `\\12\catcode `\$12\catcode
  `\&12\catcode `\#12\catcode `\^12\catcode `\_12\catcode `\%12\relax}%
\providecommand \@@startlink[1]{}%
\providecommand \@@endlink[0]{}%
\providecommand \url  [0]{\begingroup\@sanitize@url \@url }%
\providecommand \@url [1]{\endgroup\@href {#1}{\urlprefix }}%
\providecommand \urlprefix  [0]{URL }%
\providecommand \Eprint [0]{\href }%
\providecommand \doibase [0]{https://doi.org/}%
\providecommand \selectlanguage [0]{\@gobble}%
\providecommand \bibinfo  [0]{\@secondoftwo}%
\providecommand \bibfield  [0]{\@secondoftwo}%
\providecommand \translation [1]{[#1]}%
\providecommand \BibitemOpen [0]{}%
\providecommand \bibitemStop [0]{}%
\providecommand \bibitemNoStop [0]{.\EOS\space}%
\providecommand \EOS [0]{\spacefactor3000\relax}%
\providecommand \BibitemShut  [1]{\csname bibitem#1\endcsname}%
\let\auto@bib@innerbib\@empty
\bibitem [{\citenamefont {{\v S}mejkal}\ \emph {et~al.}(2023)\citenamefont {{\v
  S}mejkal}, \citenamefont {Marmodoro}, \citenamefont {Ahn}, \citenamefont
  {Gonz{\'a}lez-Hern{\'a}ndez}, \citenamefont {Turek}, \citenamefont
  {Mankovsky}, \citenamefont {Ebert}, \citenamefont {D'Souza}, \citenamefont
  {{\v S}ipr}, \citenamefont {Sinova},\ and\ \citenamefont
  {Jungwirth}}]{Smejkal2023}%
  \BibitemOpen
  \bibfield  {author} {\bibinfo {author} {\bibfnamefont {L.}~\bibnamefont {{\v
  S}mejkal}}, \bibinfo {author} {\bibfnamefont {A.}~\bibnamefont {Marmodoro}},
  \bibinfo {author} {\bibfnamefont {K.-H.}\ \bibnamefont {Ahn}}, \bibinfo
  {author} {\bibfnamefont {R.}~\bibnamefont {Gonz{\'a}lez-Hern{\'a}ndez}},
  \bibinfo {author} {\bibfnamefont {I.}~\bibnamefont {Turek}}, \bibinfo
  {author} {\bibfnamefont {S.}~\bibnamefont {Mankovsky}}, \bibinfo {author}
  {\bibfnamefont {H.}~\bibnamefont {Ebert}}, \bibinfo {author} {\bibfnamefont
  {S.~W.}\ \bibnamefont {D'Souza}}, \bibinfo {author} {\bibfnamefont
  {O.}~\bibnamefont {{\v S}ipr}}, \bibinfo {author} {\bibfnamefont
  {J.}~\bibnamefont {Sinova}},\ and\ \bibinfo {author} {\bibfnamefont
  {T.}~\bibnamefont {Jungwirth}},\ }\bibfield  {title} {\bibinfo {title}
  {Chiral magnons in altermagnetic {RuO}$_2$},\ }\href
  {https://doi.org/10.1103/PhysRevLett.131.256703} {\bibfield  {journal}
  {\bibinfo  {journal} {Phys. Rev. Lett.}\ }\textbf {\bibinfo {volume} {131}},\
  \bibinfo {pages} {256703} (\bibinfo {year} {2023})}\BibitemShut {NoStop}%
\bibitem [{\citenamefont {Zhang}\ \emph {et~al.}(2026)\citenamefont {Zhang},
  \citenamefont {Xie}, \citenamefont {Yu}, \citenamefont {Liu},\ and\
  \citenamefont {Liu}}]{Zhang2026}%
  \BibitemOpen
  \bibfield  {author} {\bibinfo {author} {\bibfnamefont {P.}~\bibnamefont
  {Zhang}}, \bibinfo {author} {\bibfnamefont {S.-B.}\ \bibnamefont {Xie}},
  \bibinfo {author} {\bibfnamefont {J.}~\bibnamefont {Yu}}, \bibinfo {author}
  {\bibfnamefont {Y.}~\bibnamefont {Liu}},\ and\ \bibinfo {author}
  {\bibfnamefont {C.-C.}\ \bibnamefont {Liu}},\ }\href
  {https://doi.org/10.48550/arXiv.2605.31411} {\bibinfo {title} {Odd-parity
  magnons}} (\bibinfo {year} {2026}),\ \Eprint
  {https://arxiv.org/abs/2605.31411} {arXiv:2605.31411 [cond-mat.mtrl-sci]}
  \BibitemShut {NoStop}%
\bibitem [{\citenamefont {Du}\ \emph {et~al.}(2026)\citenamefont {Du},
  \citenamefont {Zhang}, \citenamefont {Jin}, \citenamefont {Li}, \citenamefont
  {Xie}, \citenamefont {Wang}, \citenamefont {Jiang}, \citenamefont {Zhang},
  \citenamefont {Zhao},\ and\ \citenamefont {Ni}}]{Du2026}%
  \BibitemOpen
  \bibfield  {author} {\bibinfo {author} {\bibfnamefont {Q.}~\bibnamefont
  {Du}}, \bibinfo {author} {\bibfnamefont {Z.}~\bibnamefont {Zhang}}, \bibinfo
  {author} {\bibfnamefont {Y.}~\bibnamefont {Jin}}, \bibinfo {author}
  {\bibfnamefont {R.}~\bibnamefont {Li}}, \bibinfo {author} {\bibfnamefont
  {H.}~\bibnamefont {Xie}}, \bibinfo {author} {\bibfnamefont {Z.}~\bibnamefont
  {Wang}}, \bibinfo {author} {\bibfnamefont {Z.}~\bibnamefont {Jiang}},
  \bibinfo {author} {\bibfnamefont {L.}~\bibnamefont {Zhang}}, \bibinfo
  {author} {\bibfnamefont {H.}~\bibnamefont {Zhao}},\ and\ \bibinfo {author}
  {\bibfnamefont {J.}~\bibnamefont {Ni}},\ }\href
  {https://doi.org/10.48550/arXiv.2605.22294} {\bibinfo {title} {Odd-parity
  chiral magnons in collinear antiferromagnetic multiferroics}} (\bibinfo
  {year} {2026}),\ \Eprint {https://arxiv.org/abs/2605.22294} {arXiv:2605.22294
  [cond-mat.mtrl-sci]} \BibitemShut {NoStop}%
\bibitem [{\citenamefont {Liang}\ \emph {et~al.}(2026)}]{Liang2026}%
  \BibitemOpen
  Y.~Liang, X.~Yan, B.~Hao, Z.~Zhu, T.~Sui, D.~Pharis, X.~Huang,
  R.~Jain, T.~Zhou, D.~Yi, W.~Jiang, P.~Yu, I.~{\v Z}uti{\'c},
  Y.-H.~Lin, D.~C.~Ralph, and T.~Nan,
  \href{https://doi.org/10.48550/arXiv.2609.24182}{Ferroelectric switching
  of odd-parity magnon spin splitting} (2026),
  \Eprint{https://arxiv.org/abs/2609.24182}{arXiv:2609.24182 [cond-mat.mtrl-sci]}\BibitemShut{NoStop}%
\bibitem [{\citenamefont {Moriya}(1960)}]{Moriya1960}%
  \BibitemOpen
  \bibfield  {author} {\bibinfo {author} {\bibfnamefont {T.}~\bibnamefont
  {Moriya}},\ }\bibfield  {title} {\bibinfo {title} {Anisotropic superexchange
  interaction and weak ferromagnetism},\ }\href
  {https://doi.org/10.1103/PhysRev.120.91} {\bibfield  {journal} {\bibinfo
  {journal} {Phys. Rev.}\ }\textbf {\bibinfo {volume} {120}},\ \bibinfo {pages}
  {91} (\bibinfo {year} {1960})}\BibitemShut {NoStop}%
\bibitem [{\citenamefont {Fechner}\ \emph {et~al.}(2018)}]{Fechner2018}%
  \BibitemOpen
  M.~Fechner, A.~Sukhov, L.~Chotorlishvili, C.~Kenel, J.~Berakdar,
  and N.~A.~Spaldin,
  Magnetophononics: Ultrafast spin control through the lattice,
  \href{https://doi.org/10.1103/PhysRevMaterials.2.064401}{Phys. Rev.
  Materials \textbf{2}, 064401 (2018)}\BibitemShut{NoStop}%
\bibitem [{\citenamefont {Afanasiev}\ \emph {et~al.}(2021)\citenamefont
  {Afanasiev}, \citenamefont {Hortensius}, \citenamefont {Ivanov},
  \citenamefont {Sasani}, \citenamefont {Bousquet}, \citenamefont {Blanter},
  \citenamefont {Mikhaylovskiy}, \citenamefont {Kimel},\ and\ \citenamefont
  {Caviglia}}]{Afanasiev2021}%
  \BibitemOpen
  \bibfield  {author} {\bibinfo {author} {\bibfnamefont {D.}~\bibnamefont
  {Afanasiev}}, \bibinfo {author} {\bibfnamefont {J.~R.}\ \bibnamefont
  {Hortensius}}, \bibinfo {author} {\bibfnamefont {B.~A.}\ \bibnamefont
  {Ivanov}}, \bibinfo {author} {\bibfnamefont {A.}~\bibnamefont {Sasani}},
  \bibinfo {author} {\bibfnamefont {E.}~\bibnamefont {Bousquet}}, \bibinfo
  {author} {\bibfnamefont {Y.~M.}\ \bibnamefont {Blanter}}, \bibinfo {author}
  {\bibfnamefont {R.~V.}\ \bibnamefont {Mikhaylovskiy}}, \bibinfo {author}
  {\bibfnamefont {A.~V.}\ \bibnamefont {Kimel}},\ and\ \bibinfo {author}
  {\bibfnamefont {A.~D.}\ \bibnamefont {Caviglia}},\ }\bibfield  {title}
  {\bibinfo {title} {Ultrafast control of magnetic interactions via
  light-driven phonons},\ }\href {https://doi.org/10.1038/s41563-021-00922-7}
  {\bibfield  {journal} {\bibinfo  {journal} {Nat. Mater.}\ }\textbf {\bibinfo
  {volume} {20}},\ \bibinfo {pages} {607} (\bibinfo {year} {2021})}\BibitemShut
  {NoStop}%
\bibitem [{\citenamefont {C{\'e}pas}\ and\ \citenamefont
  {Ziman}(2004)}]{Cepas2004}%
  \BibitemOpen
  \bibfield  {author} {\bibinfo {author} {\bibfnamefont {O.}~\bibnamefont
  {C{\'e}pas}}\ and\ \bibinfo {author} {\bibfnamefont {T.}~\bibnamefont
  {Ziman}},\ }\bibfield  {title} {\bibinfo {title} {Theory of phonon-assisted
  forbidden optical transitions in spin-gap systems},\ }\href
  {https://doi.org/10.1103/PhysRevB.70.024404} {\bibfield  {journal} {\bibinfo
  {journal} {Phys. Rev. B}\ }\textbf {\bibinfo {volume} {70}},\ \bibinfo
  {pages} {024404} (\bibinfo {year} {2004})}\BibitemShut {NoStop}%
\bibitem [{\citenamefont {Ma}\ and\ \citenamefont {Wang}(2025)}]{Ma2025}%
  \BibitemOpen
  \bibfield  {author} {\bibinfo {author} {\bibfnamefont {B.}~\bibnamefont
  {Ma}}\ and\ \bibinfo {author} {\bibfnamefont {Z.~D.}\ \bibnamefont {Wang}},\
  }\bibfield  {title} {\bibinfo {title} {Band topology and dynamic
  multiferroicity induced from dynamical {Dzyaloshinskii-Moriya} interactions
  in centrosymmetric lattices},\ }\href {https://doi.org/10.1103/sfvl-3qrg}
  {\bibfield  {journal} {\bibinfo  {journal} {Phys. Rev. Lett.}\ }\textbf
  {\bibinfo {volume} {135}},\ \bibinfo {pages} {266702} (\bibinfo {year}
  {2025})}\BibitemShut {NoStop}%
\bibitem [{Sup()}]{SupplementalMaterial}%
  \BibitemOpen
  \href@noop {} {}\bibinfo {note} {See Supplemental Material for details of
  the spin--phonon model, symmetry analysis, driven spin dynamics and
  transport, and first-principles calculations, including
  \mbox{Refs.~\cite{ShenMagBerry2026,MAGNDATA1249,Kresse1996,Blochl1994,KresseJoubert1999,Perdew1996,Dudarev1998,Greven1995,Togo2023,Xiang2011,Sabani2020}}}\BibitemShut
  {NoStop}%
\bibitem [{\citenamefont {Shen}\ and\ \citenamefont {Ren}(2026)}]{ShenMagBerry2026}%
  \BibitemOpen
  X.~Shen and W.~Ren,
  \href{https://doi.org/10.48550/arXiv.2611.18731}{{MagBerry}: A {Julia}
  package for modeling magnon and phonon topology and transport}
  (2026),\ \Eprint{https://arxiv.org/abs/2611.18731}{arXiv:2611.18731
  [cond-mat.other]}\BibitemShut{NoStop}%
\bibitem [{MAG()}]{MAGNDATA1249}%
  \BibitemOpen
  \href@noop {} {}\bibinfo {note}
  {\href{https://cryst.ehu.es/magndata/index.php?index=1.249}{{MAGNDATA}, entry
  1.249, magnetic structure of {K$_2$NiF$_4$} at 77~K}}\BibitemShut {NoStop}%
\bibitem [{\citenamefont {Kresse}\ and\ \citenamefont
  {Furthm{\"u}ller}(1996)}]{Kresse1996}%
  \BibitemOpen
  \bibfield  {author} {\bibinfo {author} {\bibfnamefont {G.}~\bibnamefont
  {Kresse}}\ and\ \bibinfo {author} {\bibfnamefont {J.}~\bibnamefont
  {Furthm{\"u}ller}},\ }\bibfield  {title} {\bibinfo {title} {Efficient
  iterative schemes for ab initio total-energy calculations using a plane-wave
  basis set},\ }\href {https://doi.org/10.1103/PhysRevB.54.11169} {\bibfield
  {journal} {\bibinfo  {journal} {Phys. Rev. B}\ }\textbf {\bibinfo {volume}
  {54}},\ \bibinfo {pages} {11169} (\bibinfo {year} {1996})}\BibitemShut
  {NoStop}%
\bibitem [{\citenamefont {Bl{\"o}chl}(1994)}]{Blochl1994}%
  \BibitemOpen
  \bibfield  {author} {\bibinfo {author} {\bibfnamefont {P.~E.}\ \bibnamefont
  {Bl{\"o}chl}},\ }\bibfield  {title} {\bibinfo {title} {Projector
  augmented-wave method},\ }\href {https://doi.org/10.1103/PhysRevB.50.17953}
  {\bibfield  {journal} {\bibinfo  {journal} {Phys. Rev. B}\ }\textbf {\bibinfo
  {volume} {50}},\ \bibinfo {pages} {17953} (\bibinfo {year}
  {1994})}\BibitemShut {NoStop}%
\bibitem [{\citenamefont {Kresse}\ and\ \citenamefont
  {Joubert}(1999)}]{KresseJoubert1999}%
  \BibitemOpen
  \bibfield  {author} {\bibinfo {author} {\bibfnamefont {G.}~\bibnamefont
  {Kresse}}\ and\ \bibinfo {author} {\bibfnamefont {D.}~\bibnamefont
  {Joubert}},\ }\bibfield  {title} {\bibinfo {title} {From ultrasoft
  pseudopotentials to the projector augmented-wave method},\ }\href
  {https://doi.org/10.1103/PhysRevB.59.1758} {\bibfield  {journal} {\bibinfo
  {journal} {Phys. Rev. B}\ }\textbf {\bibinfo {volume} {59}},\ \bibinfo
  {pages} {1758} (\bibinfo {year} {1999})}\BibitemShut {NoStop}%
\bibitem [{\citenamefont {Perdew}\ \emph {et~al.}(1996)\citenamefont {Perdew},
  \citenamefont {Burke},\ and\ \citenamefont {Ernzerhof}}]{Perdew1996}%
  \BibitemOpen
  \bibfield  {author} {\bibinfo {author} {\bibfnamefont {J.~P.}\ \bibnamefont
  {Perdew}}, \bibinfo {author} {\bibfnamefont {K.}~\bibnamefont {Burke}},\ and\
  \bibinfo {author} {\bibfnamefont {M.}~\bibnamefont {Ernzerhof}},\ }\bibfield
  {title} {\bibinfo {title} {Generalized gradient approximation made simple},\
  }\href {https://doi.org/10.1103/PhysRevLett.77.3865} {\bibfield  {journal}
  {\bibinfo  {journal} {Phys. Rev. Lett.}\ }\textbf {\bibinfo {volume} {77}},\
  \bibinfo {pages} {3865} (\bibinfo {year} {1996})}\BibitemShut {NoStop}%
\bibitem [{\citenamefont {Dudarev}\ \emph {et~al.}(1998)\citenamefont
  {Dudarev}, \citenamefont {Botton}, \citenamefont {Savrasov}, \citenamefont
  {Humphreys},\ and\ \citenamefont {Sutton}}]{Dudarev1998}%
  \BibitemOpen
  \bibfield  {author} {\bibinfo {author} {\bibfnamefont {S.~L.}\ \bibnamefont
  {Dudarev}}, \bibinfo {author} {\bibfnamefont {G.~A.}\ \bibnamefont {Botton}},
  \bibinfo {author} {\bibfnamefont {S.~Y.}\ \bibnamefont {Savrasov}}, \bibinfo
  {author} {\bibfnamefont {C.~J.}\ \bibnamefont {Humphreys}},\ and\ \bibinfo
  {author} {\bibfnamefont {A.~P.}\ \bibnamefont {Sutton}},\ }\bibfield  {title}
  {\bibinfo {title} {Electron-energy-loss spectra and the structural stability
  of nickel oxide: An {LSDA+$U$} study},\ }\href
  {https://doi.org/10.1103/PhysRevB.57.1505} {\bibfield  {journal} {\bibinfo
  {journal} {Phys. Rev. B}\ }\textbf {\bibinfo {volume} {57}},\ \bibinfo
  {pages} {1505} (\bibinfo {year} {1998})}\BibitemShut {NoStop}%
\bibitem [{\citenamefont {Greven}\ \emph {et~al.}(1995)}]{Greven1995}%
  \BibitemOpen
  M.~Greven, R.~J.~Birgeneau, Y.~Endoh, M.~A.~Kastner, M.~Matsuda, and
  G.~Shirane, Neutron scattering study of the two-dimensional spin $S=1/2$
  square-lattice {Heisenberg} antiferromagnet {Sr$_2$CuO$_2$Cl$_2$},
  \href{https://doi.org/10.1007/BF01313844}{Z. Phys. B \textbf{96},
  465--477 (1995)}\BibitemShut{NoStop}%
\bibitem [{\citenamefont {Togo}(2023)}]{Togo2023}%
  \BibitemOpen
  \bibfield  {author} {\bibinfo {author} {\bibfnamefont {A.}~\bibnamefont
  {Togo}},\ }\bibfield  {title} {\bibinfo {title} {First-principles phonon
  calculations with {Phonopy} and {Phono3py}},\ }\href
  {https://doi.org/10.7566/JPSJ.92.012001} {\bibfield  {journal} {\bibinfo
  {journal} {J. Phys. Soc. Jpn.}\ }\textbf {\bibinfo {volume} {92}},\ \bibinfo
  {pages} {012001} (\bibinfo {year} {2023})}\BibitemShut {NoStop}%
\bibitem [{\citenamefont {Xiang}\ \emph {et~al.}(2011)\citenamefont {Xiang},
  \citenamefont {Kan}, \citenamefont {Wei}, \citenamefont {Whangbo},\ and\
  \citenamefont {Gong}}]{Xiang2011}%
  \BibitemOpen
  \bibfield  {author} {\bibinfo {author} {\bibfnamefont {H.~J.}\ \bibnamefont
  {Xiang}}, \bibinfo {author} {\bibfnamefont {E.~J.}\ \bibnamefont {Kan}},
  \bibinfo {author} {\bibfnamefont {S.-H.}\ \bibnamefont {Wei}}, \bibinfo
  {author} {\bibfnamefont {M.-H.}\ \bibnamefont {Whangbo}},\ and\ \bibinfo
  {author} {\bibfnamefont {X.~G.}\ \bibnamefont {Gong}},\ }\bibfield  {title}
  {\bibinfo {title} {Predicting the spin-lattice order of frustrated systems
  from first principles},\ }\href {https://doi.org/10.1103/PhysRevB.84.224429}
  {\bibfield  {journal} {\bibinfo  {journal} {Phys. Rev. B}\ }\textbf {\bibinfo
  {volume} {84}},\ \bibinfo {pages} {224429} (\bibinfo {year}
  {2011})}\BibitemShut {NoStop}%
\bibitem [{\citenamefont {{\v S}abani}\ \emph {et~al.}(2020)\citenamefont {{\v
  S}abani}, \citenamefont {Bacaksiz},\ and\ \citenamefont {Milo{\v
  s}evi{\'c}}}]{Sabani2020}%
  \BibitemOpen
  \bibfield  {author} {\bibinfo {author} {\bibfnamefont {D.}~\bibnamefont {{\v
  S}abani}}, \bibinfo {author} {\bibfnamefont {C.}~\bibnamefont {Bacaksiz}},\
  and\ \bibinfo {author} {\bibfnamefont {M.~V.}\ \bibnamefont {Milo{\v
  s}evi{\'c}}},\ }\bibfield  {title} {\bibinfo {title} {{\emph{Ab initio}}
  methodology for magnetic exchange parameters: Generic four-state energy
  mapping onto a {Heisenberg} spin hamiltonian},\ }\href
  {https://doi.org/10.1103/PhysRevB.102.014457} {\bibfield  {journal} {\bibinfo
   {journal} {Phys. Rev. B}\ }\textbf {\bibinfo {volume} {102}},\ \bibinfo
  {pages} {014457} (\bibinfo {year} {2020})}\BibitemShut {NoStop}%
\bibitem [{\citenamefont {Keffer}(1962)}]{Keffer1962}%
  \BibitemOpen
  \bibfield  {author} {\bibinfo {author} {\bibfnamefont {F.}~\bibnamefont
  {Keffer}},\ }\bibfield  {title} {\bibinfo {title} {Moriya interaction and the
  problem of the spin arrangements in {$\beta\mathrm{MnS}$}},\ }\href
  {https://doi.org/10.1103/PhysRev.126.896} {\bibfield  {journal} {\bibinfo
  {journal} {Phys. Rev.}\ }\textbf {\bibinfo {volume} {126}},\ \bibinfo {pages}
  {896} (\bibinfo {year} {1962})}\BibitemShut {NoStop}%
\bibitem [{\citenamefont {Holstein}\ and\ \citenamefont
  {Primakoff}(1940)}]{HolsteinPrimakoff1940}%
  \BibitemOpen
  \bibfield  {author} {\bibinfo {author} {\bibfnamefont {T.}~\bibnamefont
  {Holstein}}\ and\ \bibinfo {author} {\bibfnamefont {H.}~\bibnamefont
  {Primakoff}},\ }\bibfield  {title} {\bibinfo {title} {Field dependence of the
  intrinsic domain magnetization of a ferromagnet},\ }\href
  {https://doi.org/10.1103/PhysRev.58.1098} {\bibfield  {journal} {\bibinfo
  {journal} {Phys. Rev.}\ }\textbf {\bibinfo {volume} {58}},\ \bibinfo {pages}
  {1098} (\bibinfo {year} {1940})}\BibitemShut {NoStop}%
\bibitem [{\citenamefont {Colpa}(1978)}]{Colpa1978}%
  \BibitemOpen
  \bibfield  {author} {\bibinfo {author} {\bibfnamefont {J.~H.~P.}\
  \bibnamefont {Colpa}},\ }\bibfield  {title} {\bibinfo {title}
  {Diagonalization of the quadratic boson {Hamiltonian}},\ }\href
  {https://doi.org/10.1016/0378-4371(78)90160-7} {\bibfield  {journal}
  {\bibinfo  {journal} {Physica A}\ }\textbf {\bibinfo {volume} {93}},\
  \bibinfo {pages} {327} (\bibinfo {year} {1978})}\BibitemShut {NoStop}%
\bibitem [{\citenamefont {Cheng}\ \emph {et~al.}(2016)\citenamefont {Cheng},
  \citenamefont {Daniels}, \citenamefont {Zhu},\ and\ \citenamefont
  {Xiao}}]{Cheng2016}%
  \BibitemOpen
  \bibfield  {author} {\bibinfo {author} {\bibfnamefont {R.}~\bibnamefont
  {Cheng}}, \bibinfo {author} {\bibfnamefont {M.~W.}\ \bibnamefont {Daniels}},
  \bibinfo {author} {\bibfnamefont {J.-G.}\ \bibnamefont {Zhu}},\ and\ \bibinfo
  {author} {\bibfnamefont {D.}~\bibnamefont {Xiao}},\ }\bibfield  {title}
  {\bibinfo {title} {Antiferromagnetic spin wave field-effect transistor},\
  }\href {https://doi.org/10.1038/srep24223} {\bibfield  {journal} {\bibinfo
  {journal} {Sci. Rep.}\ }\textbf {\bibinfo {volume} {6}},\ \bibinfo {pages}
  {24223} (\bibinfo {year} {2016})}\BibitemShut {NoStop}%
\bibitem [{\citenamefont {Gitgeatpong}\ \emph {et~al.}(2017)\citenamefont
  {Gitgeatpong}, \citenamefont {Zhao}, \citenamefont {Piyawongwatthana},
  \citenamefont {Qiu}, \citenamefont {Harriger}, \citenamefont {Butch},
  \citenamefont {Sato},\ and\ \citenamefont {Matan}}]{Gitgeatpong2017}%
  \BibitemOpen
  \bibfield  {author} {\bibinfo {author} {\bibfnamefont {G.}~\bibnamefont
  {Gitgeatpong}}, \bibinfo {author} {\bibfnamefont {Y.}~\bibnamefont {Zhao}},
  \bibinfo {author} {\bibfnamefont {P.}~\bibnamefont {Piyawongwatthana}},
  \bibinfo {author} {\bibfnamefont {Y.}~\bibnamefont {Qiu}}, \bibinfo {author}
  {\bibfnamefont {L.~W.}\ \bibnamefont {Harriger}}, \bibinfo {author}
  {\bibfnamefont {N.~P.}\ \bibnamefont {Butch}}, \bibinfo {author}
  {\bibfnamefont {T.~J.}\ \bibnamefont {Sato}},\ and\ \bibinfo {author}
  {\bibfnamefont {K.}~\bibnamefont {Matan}},\ }\bibfield  {title} {\bibinfo
  {title} {Nonreciprocal magnons and symmetry-breaking in the
  noncentrosymmetric antiferromagnet},\ }\href
  {https://doi.org/10.1103/PhysRevLett.119.047201} {\bibfield  {journal}
  {\bibinfo  {journal} {Phys. Rev. Lett.}\ }\textbf {\bibinfo {volume} {119}},\
  \bibinfo {pages} {047201} (\bibinfo {year} {2017})}\BibitemShut {NoStop}%
\bibitem [{\citenamefont {Sentef}\ \emph {et~al.}(2007)\citenamefont {Sentef},
  \citenamefont {Kollar},\ and\ \citenamefont {Kampf}}]{Sentef2007}%
  \BibitemOpen
  M.~Sentef, M.~Kollar, and A.~P.~Kampf,
  Spin transport in {Heisenberg} antiferromagnets in two and three dimensions,
  \href{https://doi.org/10.1103/PhysRevB.75.214403}{Phys. Rev. B \textbf{75},
  214403 (2007)}\BibitemShut{NoStop}%
\bibitem [{\citenamefont {Kubo}(1957)}]{Kubo1957}%
  \BibitemOpen
  \bibfield  {author} {\bibinfo {author} {\bibfnamefont {R.}~\bibnamefont
  {Kubo}},\ }\bibfield  {title} {\bibinfo {title} {Statistical-mechanical
  theory of irreversible processes. {I}. general theory and simple applications
  to magnetic and conduction problems},\ }\href
  {https://doi.org/10.1143/JPSJ.12.570} {\bibfield  {journal} {\bibinfo
  {journal} {J. Phys. Soc. Jpn.}\ }\textbf {\bibinfo {volume} {12}},\ \bibinfo
  {pages} {570} (\bibinfo {year} {1957})}\BibitemShut {NoStop}%
\bibitem [{\citenamefont {Vaidya}\ \emph {et~al.}(2020)\citenamefont {Vaidya},
  \citenamefont {Morley}, \citenamefont {van Tol}, \citenamefont {Liu},
  \citenamefont {Cheng}, \citenamefont {Brataas}, \citenamefont {Lederman},\
  and\ \citenamefont {del Barco}}]{Vaidya2020}%
  \BibitemOpen
  \bibfield  {author} {\bibinfo {author} {\bibfnamefont {P.}~\bibnamefont
  {Vaidya}}, \bibinfo {author} {\bibfnamefont {S.~A.}\ \bibnamefont {Morley}},
  \bibinfo {author} {\bibfnamefont {J.}~\bibnamefont {van Tol}}, \bibinfo
  {author} {\bibfnamefont {Y.}~\bibnamefont {Liu}}, \bibinfo {author}
  {\bibfnamefont {R.}~\bibnamefont {Cheng}}, \bibinfo {author} {\bibfnamefont
  {A.}~\bibnamefont {Brataas}}, \bibinfo {author} {\bibfnamefont
  {D.}~\bibnamefont {Lederman}},\ and\ \bibinfo {author} {\bibfnamefont
  {E.}~\bibnamefont {del Barco}},\ }\bibfield  {title} {\bibinfo {title}
  {Subterahertz spin pumping from an insulating antiferromagnet},\ }\href
  {https://doi.org/10.1126/science.aaz4247} {\bibfield  {journal} {\bibinfo
  {journal} {Science}\ }\textbf {\bibinfo {volume} {368}},\ \bibinfo {pages}
  {160} (\bibinfo {year} {2020})}\BibitemShut {NoStop}%
\bibitem [{\citenamefont {Qiu}\ \emph {et~al.}(2025)\citenamefont {Qiu},
  \citenamefont {Franke}, \citenamefont {Tian}, \citenamefont {Ka{\v s}par},
  \citenamefont {Rouzegar}, \citenamefont {Gueckstock}, \citenamefont {Wu},
  \citenamefont {Zhu}, \citenamefont {Jin}, \citenamefont {Xu}, \citenamefont
  {Seifert}, \citenamefont {Wu}, \citenamefont {Brouwer},\ and\ \citenamefont
  {Kampfrath}}]{Qiu2025}%
  \BibitemOpen
  \bibfield  {author} {\bibinfo {author} {\bibfnamefont {H.}~\bibnamefont
  {Qiu}}, \bibinfo {author} {\bibfnamefont {O.}~\bibnamefont {Franke}},
  \bibinfo {author} {\bibfnamefont {Y.}~\bibnamefont {Tian}}, \bibinfo {author}
  {\bibfnamefont {Z.}~\bibnamefont {Ka{\v s}par}}, \bibinfo {author}
  {\bibfnamefont {R.}~\bibnamefont {Rouzegar}}, \bibinfo {author}
  {\bibfnamefont {O.}~\bibnamefont {Gueckstock}}, \bibinfo {author}
  {\bibfnamefont {J.}~\bibnamefont {Wu}}, \bibinfo {author} {\bibfnamefont
  {M.}~\bibnamefont {Zhu}}, \bibinfo {author} {\bibfnamefont {B.}~\bibnamefont
  {Jin}}, \bibinfo {author} {\bibfnamefont {Y.}~\bibnamefont {Xu}}, \bibinfo
  {author} {\bibfnamefont {T.~S.}\ \bibnamefont {Seifert}}, \bibinfo {author}
  {\bibfnamefont {D.}~\bibnamefont {Wu}}, \bibinfo {author} {\bibfnamefont
  {P.~W.}\ \bibnamefont {Brouwer}},\ and\ \bibinfo {author} {\bibfnamefont
  {T.}~\bibnamefont {Kampfrath}},\ }\bibfield  {title} {\bibinfo {title}
  {Hallmarks of ballistic terahertz magnon currents in an antiferromagnetic
  insulator},\ }\href {https://doi.org/10.1103/mk8h-yzkj} {\bibfield  {journal}
  {\bibinfo  {journal} {Phys. Rev. Lett.}\ }\textbf {\bibinfo {volume} {135}},\
  \bibinfo {pages} {176703} (\bibinfo {year} {2025})}\BibitemShut {NoStop}%
\bibitem [{\citenamefont {Proskurin}\ \emph {et~al.}(2018)\citenamefont
  {Proskurin}, \citenamefont {Ovchinnikov}, \citenamefont {Kishine},\ and\
  \citenamefont {Stamps}}]{Proskurin2018}%
  \BibitemOpen
  \bibfield  {author} {\bibinfo {author} {\bibfnamefont {I.}~\bibnamefont
  {Proskurin}}, \bibinfo {author} {\bibfnamefont {A.~S.}\ \bibnamefont
  {Ovchinnikov}}, \bibinfo {author} {\bibfnamefont {J.-i.}\ \bibnamefont
  {Kishine}},\ and\ \bibinfo {author} {\bibfnamefont {R.~L.}\ \bibnamefont
  {Stamps}},\ }\bibfield  {title} {\bibinfo {title} {Excitation of magnon spin
  photocurrents in antiferromagnetic insulators},\ }\href
  {https://doi.org/10.1103/PhysRevB.98.134422} {\bibfield  {journal} {\bibinfo
  {journal} {Phys. Rev. B}\ }\textbf {\bibinfo {volume} {98}},\ \bibinfo
  {pages} {134422} (\bibinfo {year} {2018})}\BibitemShut {NoStop}%
\bibitem [{\citenamefont {{Vi{\~n}as Bostr{\"o}m}}\ \emph
  {et~al.}(2021)\citenamefont {{Vi{\~n}as Bostr{\"o}m}}, \citenamefont
  {Parvini}, \citenamefont {McIver}, \citenamefont {Rubio}, \citenamefont
  {Kusminskiy},\ and\ \citenamefont {Sentef}}]{Bostrom2021}%
  \BibitemOpen
  \bibfield  {author} {\bibinfo {author} {\bibfnamefont {E.}~\bibnamefont
  {{Vi{\~n}as Bostr{\"o}m}}}, \bibinfo {author} {\bibfnamefont {T.~S.}\
  \bibnamefont {Parvini}}, \bibinfo {author} {\bibfnamefont {J.~W.}\
  \bibnamefont {McIver}}, \bibinfo {author} {\bibfnamefont {A.}~\bibnamefont
  {Rubio}}, \bibinfo {author} {\bibfnamefont {S.~V.}\ \bibnamefont
  {Kusminskiy}},\ and\ \bibinfo {author} {\bibfnamefont {M.~A.}\ \bibnamefont
  {Sentef}},\ }\bibfield  {title} {\bibinfo {title} {All-optical generation of
  antiferromagnetic magnon currents via the magnon circular photogalvanic
  effect},\ }\href {https://doi.org/10.1103/PhysRevB.104.L100404} {\bibfield
  {journal} {\bibinfo  {journal} {Phys. Rev. B}\ }\textbf {\bibinfo {volume}
  {104}},\ \bibinfo {pages} {L100404} (\bibinfo {year} {2021})}\BibitemShut
  {NoStop}%
\bibitem [{\citenamefont {Fujiwara}\ \emph {et~al.}(2023)\citenamefont
  {Fujiwara}, \citenamefont {Kitamura},\ and\ \citenamefont
  {Morimoto}}]{Fujiwara2023}%
  \BibitemOpen
  \bibfield  {author} {\bibinfo {author} {\bibfnamefont {K.}~\bibnamefont
  {Fujiwara}}, \bibinfo {author} {\bibfnamefont {S.}~\bibnamefont {Kitamura}},\
  and\ \bibinfo {author} {\bibfnamefont {T.}~\bibnamefont {Morimoto}},\
  }\bibfield  {title} {\bibinfo {title} {Nonlinear spin current of photoexcited
  magnons in collinear antiferromagnets},\ }\href
  {https://doi.org/10.1103/PhysRevB.107.064403} {\bibfield  {journal} {\bibinfo
   {journal} {Phys. Rev. B}\ }\textbf {\bibinfo {volume} {107}},\ \bibinfo
  {pages} {064403} (\bibinfo {year} {2023})}\BibitemShut {NoStop}%
\bibitem [{\citenamefont {Hegstad}\ and\ \citenamefont
  {Mentink}(2025)}]{Hegstad2025}%
  \BibitemOpen
  \bibfield  {author} {\bibinfo {author} {\bibfnamefont {T.}~\bibnamefont
  {Hegstad}}\ and\ \bibinfo {author} {\bibfnamefont {J.~H.}\ \bibnamefont
  {Mentink}},\ }\href {https://doi.org/10.48550/arXiv.2507.18563} {\bibinfo
  {title} {Ultrafast coherent magnon spin currents in antiferromagnets}}
  (\bibinfo {year} {2025}),\ \Eprint {https://arxiv.org/abs/2507.18563}
  {arXiv:2507.18563} \BibitemShut {NoStop}%
\bibitem [{\citenamefont {Ursin}\ \emph {et~al.}(2026)\citenamefont {Ursin},
  \citenamefont {Kl{\"a}ui},\ and\ \citenamefont {Hals}}]{Ursin2026}%
  \BibitemOpen
  \bibfield  {author} {\bibinfo {author} {\bibfnamefont {S.~H.}\ \bibnamefont
  {Ursin}}, \bibinfo {author} {\bibfnamefont {M.}~\bibnamefont {Kl{\"a}ui}},\
  and\ \bibinfo {author} {\bibfnamefont {K.~M.~D.}\ \bibnamefont {Hals}},\
  }\bibfield  {title} {\bibinfo {title} {Tunable phonon-driven magnon spin
  currents in altermagnets},\ }\href {https://doi.org/10.1103/m3hc-w3kt}
  {\bibfield  {journal} {\bibinfo  {journal} {Phys. Rev. B}\ }\textbf {\bibinfo
  {volume} {114}},\ \bibinfo {pages} {L260403} (\bibinfo {year}
  {2026})}\BibitemShut {NoStop}%
\bibitem [{\citenamefont {Lines}(1967)}]{Lines1967}%
  \BibitemOpen
  \bibfield  {author} {\bibinfo {author} {\bibfnamefont {M.~E.}\ \bibnamefont
  {Lines}},\ }\bibfield  {title} {\bibinfo {title} {Comparative studies of
  magnetism in {KNiF$_3$} and {K$_2$NiF$_4$}},\ }\href
  {https://doi.org/10.1103/PhysRev.164.736} {\bibfield {journal} {\bibinfo
  {journal} {Phys. Rev.}\ }\textbf {\bibinfo {volume} {164}},\ \bibinfo
  {pages} {736} (\bibinfo {year} {1967})}\BibitemShut {NoStop}%
\bibitem [{\citenamefont {Legrand}\ and\ \citenamefont
  {Plumier}(1962)}]{Legrand1962}%
  \BibitemOpen
  \bibfield  {author} {\bibinfo {author} {\bibfnamefont {E.}~\bibnamefont
  {Legrand}}\ and\ \bibinfo {author} {\bibfnamefont {R.}~\bibnamefont
  {Plumier}},\ }\bibfield  {title} {\bibinfo {title} {Neutron diffraction
  investigation of antiferromagnetic {K$_2$NiF$_4$}},\ }\href
  {https://doi.org/10.1002/pssb.19620020306} {\bibfield  {journal} {\bibinfo
  {journal} {Phys. Status Solidi}\ }\textbf {\bibinfo {volume} {2}},\ \bibinfo
  {pages} {317} (\bibinfo {year} {1962})}\BibitemShut {NoStop}%
\bibitem [{\citenamefont {Birgeneau}\ \emph {et~al.}(1969)\citenamefont
  {Birgeneau}, \citenamefont {Guggenheim},\ and\ \citenamefont
  {Shirane}}]{Birgeneau1969}%
  \BibitemOpen
  \bibfield  {author} {\bibinfo {author} {\bibfnamefont {R.~J.}\ \bibnamefont
  {Birgeneau}}, \bibinfo {author} {\bibfnamefont {H.~J.}\ \bibnamefont
  {Guggenheim}},\ and\ \bibinfo {author} {\bibfnamefont {G.}~\bibnamefont
  {Shirane}},\ }\bibfield  {title} {\bibinfo {title} {Neutron scattering from
  {K$_2$NiF$_4$}: A two-dimensional {Heisenberg} antiferromagnet},\ }\href
  {https://doi.org/10.1103/PhysRevLett.22.720} {\bibfield  {journal} {\bibinfo
  {journal} {Phys. Rev. Lett.}\ }\textbf {\bibinfo {volume} {22}},\ \bibinfo
  {pages} {720} (\bibinfo {year} {1969})}\BibitemShut {NoStop}%
\bibitem [{\citenamefont {Skalyo}\ \emph {et~al.}(1969)\citenamefont {Skalyo},
  \citenamefont {Shirane}, \citenamefont {Birgeneau},\ and\ \citenamefont
  {Guggenheim}}]{Skalyo1969}%
  \BibitemOpen
  \bibfield  {author} {\bibinfo {author} {\bibfnamefont {J.}~\bibnamefont
  {Skalyo}, \bibfnamefont {Jr.}}, \bibinfo {author} {\bibfnamefont
  {G.}~\bibnamefont {Shirane}}, \bibinfo {author} {\bibfnamefont {R.~J.}\
  \bibnamefont {Birgeneau}},\ and\ \bibinfo {author} {\bibfnamefont {H.~J.}\
  \bibnamefont {Guggenheim}},\ }\bibfield  {title} {\bibinfo {title} {Magnons
  at low and high temperatures in the planar antiferromagnet {K$_2$NiF$_4$}},\
  }\href {https://doi.org/10.1103/PhysRevLett.23.1394} {\bibfield  {journal}
  {\bibinfo  {journal} {Phys. Rev. Lett.}\ }\textbf {\bibinfo {volume} {23}},\
  \bibinfo {pages} {1394} (\bibinfo {year} {1969})}\BibitemShut {NoStop}%
\bibitem [{\citenamefont {Strobel}\ and\ \citenamefont
  {Geick}(1982)}]{Strobel1982}%
  \BibitemOpen
  \bibfield  {author} {\bibinfo {author} {\bibfnamefont {K.}~\bibnamefont
  {Strobel}}\ and\ \bibinfo {author} {\bibfnamefont {R.}~\bibnamefont
  {Geick}},\ }\bibfield  {title} {\bibinfo {title} {Application of interionic
  potentials to perovskite-type layer structures},\ }\href
  {https://doi.org/10.1088/0022-3719/15/10/011} {\bibfield  {journal} {\bibinfo
   {journal} {J. Phys. C: Solid State Phys.}\ }\textbf {\bibinfo {volume}
  {15}},\ \bibinfo {pages} {2105} (\bibinfo {year} {1982})}\BibitemShut
  {NoStop}%
\bibitem [{\citenamefont {{Jayakrishnan SS}}\ and\ \citenamefont
  {Bansal}(2026)}]{Jayakrishnan2026}%
  \BibitemOpen
  \bibfield  {author} {\bibinfo {author} {\bibnamefont {{Jayakrishnan SS}}}\
  and\ \bibinfo {author} {\bibfnamefont {D.}~\bibnamefont {Bansal}},\
  }\bibfield  {title} {\bibinfo {title} {Probing phonon-driven modulation of
  exchange pathways and renormalization of exchange interaction in {Heisenberg}
  antiferromagnet {KNiF$_3$}},\ }\href {https://doi.org/10.1103/ps5k-mrgz}
  {\bibfield  {journal} {\bibinfo  {journal} {Phys. Rev. B}\ }\textbf {\bibinfo
  {volume} {114}},\ \bibinfo {pages} {254306} (\bibinfo {year}
  {2026})}\BibitemShut {NoStop}%
\bibitem [{\citenamefont {Liu}\ \emph {et~al.}(2026)\citenamefont {Liu},
  \citenamefont {Yu}, \citenamefont {Zhang},\ and\ \citenamefont
  {Liu}}]{LiuHierarchy2026}%
  \BibitemOpen
  \bibfield  {author} {\bibinfo {author} {\bibfnamefont {Y.}~\bibnamefont
  {Liu}}, \bibinfo {author} {\bibfnamefont {J.}~\bibnamefont {Yu}}, \bibinfo
  {author} {\bibfnamefont {P.}~\bibnamefont {Zhang}},\ and\ \bibinfo {author}
  {\bibfnamefont {C.-C.}\ \bibnamefont {Liu}},\ }\href
  {https://doi.org/10.48550/arXiv.2607.19303} {\bibinfo {title} {Complete
  hierarchy of nonrelativistic odd-parity spin splitting in collinear magnets}}
  (\bibinfo {year} {2026}),\ \Eprint {https://arxiv.org/abs/2607.19303}
  {arXiv:2607.19303 [cond-mat.mtrl-sci]} \BibitemShut {NoStop}%
\end{thebibliography}%
\end{document}